\documentclass[aps,prb,reprint,floatfix,superscriptaddress]{revtex4-2}
\usepackage[english]{babel}
\usepackage{epsfig}
\usepackage{amsmath}
\usepackage{enumerate}
\usepackage{bbold}
\usepackage{comment}
\usepackage{hyperref}

\usepackage{tikz}

\usepackage{amsmath,amsfonts,bm,mathrsfs,dsfont,amssymb,xfrac,bigints,cancel,mathtools,braket}

\usepackage{soul}

\renewcommand{\vec}[1]{{\bm{#1}}}
\newcommand{\ii}{\mathrm{i}}
\newcommand{\dd}{\mathrm{d}}

\usepackage{xcolor}
\definecolor{revisionred}{RGB}{178,28,39}

\hypersetup{hidelinks}
\begin{document}

\begin{abstract}
We investigate entanglement growth after a global quantum quench in integrable field theories using a form-factor expansion of branch-point twist fields. Resonant processes generate the linear growth of half-line entropies, while interference between particle-number sectors produces oscillatory corrections. A determinant representation enables a complete resummation of the terms responsible for linear growth. This approach provides a microscopic derivation of entanglement dynamics in interacting integrable theories and a route to quantitative descriptions of out-of-equilibrium many-body systems.
\end{abstract}

\title{Dynamics of entanglement entropy after a global quantum quench in integrable field theories}
\author{Emanuele Di Salvo}
\affiliation{Institute for Theoretical Condensed Matter Physics, Karlsruhe Institute of Technology, 76131 Karlsruhe, Germany}
\affiliation{Institute for Quantum Materials and Technologies, Karlsruhe Institute of Technology, 76344 Eggenstein-Leopoldshafen, Germany}

\author{Jacopo de Nardis}
\affiliation{Laboratoire de Physique Théorique et Modélisation, CNRS UMR 8089, CY Cergy Paris Université,
Cergy-Pontoise Cedex 95302, France}

\author{Dirk Schuricht}
\affiliation{Institute for Theoretical Physics, Utrecht University, 3584CC Utrecht, The Netherlands.}

\maketitle

\textit{Introduction.}
How a closed quantum system relaxes locally while evolving unitarily is a central problem in many-body physics~\cite{Polkovnikov2011,Mori2018}.
Integrable systems offer a controlled setting: their extensive conserved charges constrain relaxation and generally lead to a generalized Gibbs ensemble rather than an ordinary thermal ensemble~\cite{Mussardo2010,Rigol2007}.
Entanglement entropy (EE) grows during this local relaxation even though the global state remains pure. Understanding the microscopic connection between these processes is therefore of particular interest.
Integrable field theories describe universal low-energy regimes of several one-dimensional systems~\cite{Mussardo2010,EsslerKonik2005}.
Their exact scattering data and form factors make it possible to relate the relaxation of semi-local observables to the evolution of EE~\cite{Rossini2010,DiSalvo2025}.
In the replica approach, EE is related to expectation values of branch-point twist fields, which cyclically permute the replicas~\cite{Cardy2008}.

\begin{figure}
    \centering
    \includegraphics[width=0.48\textwidth]{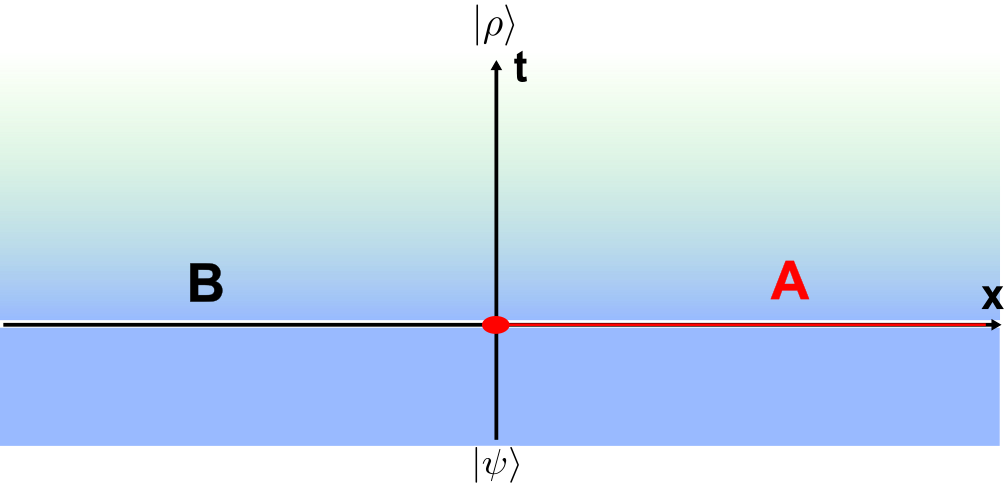}
    \caption{Entanglement entropy of the bipartition $A\cup B$, with subsystem $A$ shown in red. At $t=0$, the system is prepared in the state $\ket{\psi}$ and then evolves unitarily. At late times, its local observables are described by a stationary macrostate represented by $\ket{\rho}$.}
    \label{fig: geometry}
\end{figure}

\begin{figure*}[t]
    \centering
    \includegraphics[width=\textwidth]{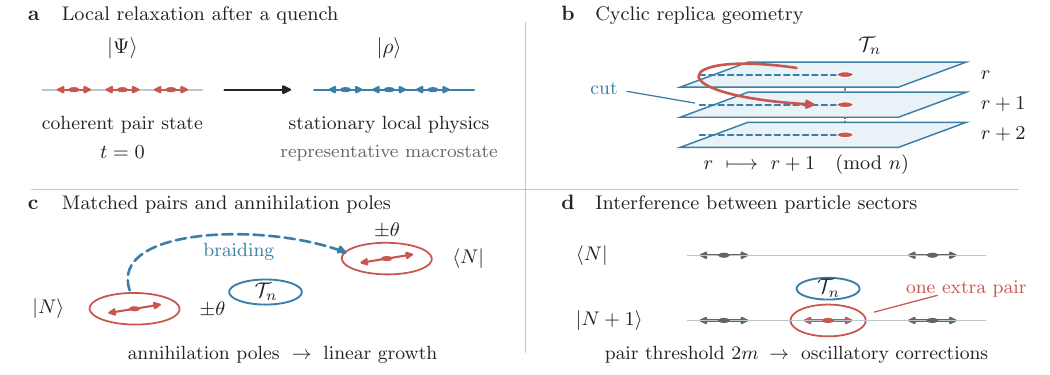}
    \caption{Microscopic processes underlying the EE evolution.
    (a) A paired initial state evolves unitarily, while its local observables relax to values represented by a stationary macrostate $|\rho\rangle$.
    (b) The branch-point twist field $\mathcal{T}_n$ cyclically connects the sheets of the replica Riemann surface.
    (c) Matched incoming and outgoing pairs generate annihilation poles and the terms responsible for linear growth; $N$ labels the number of pairs in each state.
    (d) Interference between sectors differing by a finite number of pairs produces oscillatory corrections. For a single species of mass $m$, the threshold frequency is $2m$. The illustration shows interference between states differing by one particle pair.}
    \label{fig: EE}
\end{figure*}

EE quantifies correlations between a subsystem and its complement in a pure state~\cite{CalabreseCardy2004}.
In integrable lattice models and field theories, equilibrium EE has been studied extensively, both analytically and numerically~\cite{CalabreseCardy2004,CastroAlvaredo2009,Vidal2003,Latorre2004,Jin04,Its05,Tagliacozzo2008,Fuehringer2008,Alba2009,Pollmann2009,Hastings2010,DeChiara2012}.
For out-of-equilibrium dynamics~\cite{CalabreseCardy2005,CalabreseCardy2009,Fagotti2008,AlbaCalabrese2017,DeChiara2006,Lauchli2008,Blass2012,Cotler2016,CastroAlvaredo2019}, the quasiparticle picture~\cite{CalabreseCardy2009,AlbaCalabrese2017} attributes EE growth to the ballistic motion of entangled quasiparticle pairs created by a sudden change in a system parameter.
This picture predicts the linearly growing contribution but does not resolve the individual microscopic processes that generate it. We seek to establish that connection in integrable field theories.
Analytic results are available for free and conformal theories~\cite{CalabreseCardy2009,CastroAlvaredo2019}, while spacetime duality addresses the growth of R\'enyi entropies in interacting integrable systems~\cite{Bertini2022}.
Their stationary values have been derived using the quench action method~\cite{AlbaCalabreseRenyi17}.

In this Letter, we develop a microscopic form-factor description based on the analytic properties of branch-point twist fields, a class of semi-local operators~\cite{Cardy2008}.
We partition a one-dimensional system into $A=(0,\infty)$ and $B=(-\infty,0)$, with one entangling point at $x=0$ (Fig.~\ref{fig: geometry}), and take the thermodynamic limit before the late-time limit.
This setup isolates the growth regime and reduces the calculation to a twist-field one-point function. For a finite interval of length $\ell$, growth instead crosses over to saturation on a timescale $\ell/(2v)$, where $v$ is the maximal quasiparticle velocity; on a lattice, propagation is constrained by the Lieb-Robinson bound~\cite{LiebRobinson}.
The leading extensive saturation value follows from the thermodynamic entropy of the stationary state~\cite{AlbaCalabrese2017}.

We consider the half-line EE $S(t)$ and its R\'enyi generalizations $S_n(t)$ after a global quantum quench~\footnote{We use natural units $\hbar=c=1$ throughout.}.
Initially, the system is in the ground state $|\Omega\rangle_0$ of a Hamiltonian with coupling $\lambda_0$. At $t=0$, the coupling changes suddenly to $\lambda$~\cite{Polkovnikov2011,Mori2018,DiSalvo2025}.
Because the pre-quench ground state is generally not an eigenstate of the post-quench Hamiltonian, it undergoes nontrivial unitary dynamics. We denote this initial state by $|\Psi\rangle=|\Omega\rangle_0$.
We describe the post-quench excitations using Faddeev-Zamolodchikov operators~\cite{Smirnov1992} $A^{(\dagger)}_a(\theta)$, where $a$ labels the particle species and $\theta$ its rapidity~\cite{Mussardo2010}.
We assume that the initial state has the squeezed form
\begin{equation}
\label{eq: SqSt}
    |\Psi\rangle = \mathcal{N}\exp{\left\{\sum_{a,b=1}^g\int_0^{\infty}\frac{\dd\theta}{2\pi}K_{ab}(\theta)A_a^\dagger(-\theta)A_b^\dagger(\theta)\right\}}|\Omega\rangle,
\end{equation}
which is normalized, $\langle\Psi|\Psi\rangle=1$, under finite-volume regularization~\cite{BertiniPiroliCalabrese2016}.
Translation invariance requires zero total momentum for each pair.
With the rapidities used in Eq.~\eqref{eq: SqSt}, this restricts nonzero $K_{ab}$ to equal-mass species; unequal-mass pairs require opposite momenta with different rapidities~\cite{GhoshalZamolodchikov1993}.
The squeezed-state form~\eqref{eq: SqSt} is not guaranteed for a generic interacting quench; although it is supported in specific field-theory settings~\cite{Sotiriadis2014}, it remains a central assumption of this work.
The amplitudes $K_{ab}(\theta)$ specify the entangled pairs created by $A_a^\dagger(-\theta)A_b^\dagger(\theta)$ and thus encode the initial state within this ansatz.
To study EE dynamics, we use form-factor methods~\cite{Granet2020,Cardy2008,DiSalvo2025,Smirnov1992}, finite-volume regularization~\cite{Pozsgay2008}, and the quench action method~\cite{Caux2013}.

The quench action method identifies a stationary macrostate whose local properties can be represented by an eigenstate $|\rho\rangle$ of the post-quench Hamiltonian~\footnote{This is a statement about local relaxation, not convergence of the global pure state to an eigenstate.}.
The evolution from the initial state $\ket{\psi}$ to $\ket{\rho}$ is sketched in Fig.~\ref{fig: EE}a.
The macrostate is characterized by particle and hole densities $\rho_a^{(p)}$ and $\rho_a^{(h)}$, with $\rho_a^{(t)}=\rho_a^{(p)}+\rho_a^{(h)}$.
The pair amplitudes $K_{ab}(\theta)$ determine these densities through the appropriate thermodynamic Bethe ansatz equations~\cite{Caux2013}.
The quench action method also provides a representation of operator expectation values that enables exact resummation of the relevant form-factor contributions~\cite{Caux2013}.

\textit{Results.}
Let $\rho_A(t)$ be the reduced density matrix of the half-line, and let $\mathcal{Z}_n(t)=\operatorname{Tr}\rho_A^n(t)$ denote its replica partition function. We write $S_n(t)$ for the corresponding R\'enyi entropy.
In the thermodynamic Bethe ansatz~\cite{Mussardo2010}, the Yang-Yang entropy densities of each species and of the full system are
\begin{equation}
\label{eq: YYE}
\begin{split}
s_{YY,an}(\theta)&=\rho_{a,n}^{(t)}(\theta)\log\rho_{a,n}^{(t)}(\theta)\\
&-\rho_{a,n}^{(p)}(\theta)\log\rho_{a,n}^{(p)}(\theta)-\rho_{a,n}^{(h)}(\theta)\log\rho_{a,n}^{(h)}(\theta),\\
s_{YY,n}(\theta)&=\sum_a s_{YY,an}(\theta),
\end{split}
\end{equation}
while the corresponding mode filling is
\begin{equation}
\label{eq: xDef}
x_{a,n}(\theta)=\frac{\rho_{a,n}^{(p)}(\theta)}{\rho_{a,n}^{(t)}(\theta)}.
\end{equation}
The dispersion of the particles $\epsilon_a(\theta)$ is also modified by the presence of a thermal background~\cite{Mussardo2010}.
In interacting theories, the densities and stationary Yang-Yang entropy depend on the replica number $n$ through the thermodynamic Bethe ansatz. This dependence disappears in the limit $n\to1$.
We decompose the R\'enyi entropy as
\begin{equation}
    \label{eq: Result}
    S_n(t)=\frac{\log\mathcal{Z}_n(t)}{n-1}=R_n t+\delta S_n(t).
\end{equation}
Here $R_n$ is the linear growth rate, and $\delta S_n(t)$ contains the remaining contributions. These terms arise from distinct microscopic processes, summarized in Fig.~\ref{fig: EE}.
The EE follows by analytically continuing the replica number to $n\to1^+$~\cite{Cardy2008}.

The growth rate of the $n$th R\'enyi entropy is
\begin{equation}
    \label{eq: RERes}
    R_n = 2\sum_a\int_0^\infty\frac{\dd\theta}{2\pi}\,
\epsilon_a'(\theta)\frac{\log[x_{a,n}^n+(1-x_{a,n})^n]}{1-n}.
\end{equation}
This is one of our main results. Taking the replica limit $n\to1^+$, we obtain the EE growth rate
\begin{equation}
    \label{eq: EERes}
    R_1 = -2\sum_a\int_0^\infty\frac{\dd\theta}{2\pi} \frac{\epsilon_a'(\theta)}{\rho_a^{(t)}(\theta)}s_{YY,a1}(\theta).
\end{equation}
The associated stationary-state dressed velocities are
\begin{equation}
    \label{eq: dressedVel}
    v^{\rm eff}_a(\theta) = \frac{\epsilon'_a(\theta)}{2\pi\rho^{(t)}_a(\theta)}.
\end{equation}
Deriving the EE growth rate requires an exact resummation of the relevant form-factor terms (see End Matter). The resulting expression agrees with the spacetime-duality result of Ref.~\cite{Bertini2022} for quenches with squeezed initial states and with the quasiparticle prediction of Ref.~\cite{Alba2009}.
Our calculation supplies a microscopic derivation of this growth rate.

Oscillatory corrections can be organized in an expansion by the number of particle pairs involved in each interference process. Formally, for an $n$-replica theory,
\begin{equation}
\label{eq: REosc}
    \delta S_n(t)=
    \frac{1}{1-n}
    \log\left[\sum_{k=0}^\infty \sum_{\vec{a},\vec{b}}\int_{0}^{+\infty}\frac{\dd\theta}{2\pi}\sigma^n_{2k,\vec{a}\vec{b}}(-\theta_k,\dots,\theta_k)\right]
\end{equation}
where
\begin{align}
    &\sigma^n_{2k,\vec{a}\vec{b}}(-\theta_k,\dots,\theta_k) =\\ &\left[\prod_{j=1}^k K_{a_jb_j}(\theta_j)e^{\ii (m_{a_j}+m_{b_j})t\cosh\theta_j}\right]\hat{f}^n_{2k,\vec{a}\vec{b}}(-\theta_k,\dots,\theta_k),\nonumber
\end{align}
and $\hat{f}^n_{2k,\vec{a}\vec{b}}$ denotes a reduced twist-field form factor~\cite{Cardy2008,CastroAlvaredo2009}.
For a single particle species, the leading correction involving the fewest particles has the late-time form
\begin{equation}
\label{eq: oscillation}
\delta S_1(t)= A\frac{\cos(2mt+\varphi)}{(mt)^{3/2}}+\dots,\qquad mt\gg1,
\end{equation}
where $A$ and $\varphi$ depend on the small-rapidity behavior of the quench amplitude $K(\theta)$, and by $m$ we are taking the lowest particle mass.
Interference between states with different particle numbers produces power-law-decaying terms whose frequencies equal the differences between their rest energies~\cite{CastroAlvaredo2019}.
These terms can be important at early times, before linear growth dominates.

\textit{Replica trick and twist fields.} We now outline the mains steps of the calculation.
For an interval $A=(0,\ell)$, the replica construction expresses $\mathcal{Z}_n=\operatorname{Tr}\rho_A^n$ as a twist-field two-point function~\cite{Cardy2008}.
Writing $\langle\cdot\rangle_{\Psi,n}$ for the normalized expectation value in $|\Psi\rangle^{\otimes n}$,
\begin{equation}
\mathcal{Z}_n(\ell;t)=\varepsilon^{2d_n}
\langle\mathcal{T}_n^\dagger(0,t)\mathcal{T}_n(\ell,t)\rangle_{\Psi,n}.
\end{equation}
Here $\varepsilon$ is the short-distance cutoff and $d_n$ is the twist-field scaling dimension. We fix the twist-field normalization to one and use normalized states, so that $\mathcal{Z}_1=1$~\cite{Cardy2008}.
The R\'enyi entropy is $S_n=\log \mathcal{Z}_n/(1-n)$; analytic continuation to $n=1$ gives the EE.

For a half-line, the entangling point lies at $x=0$.
Using clustering~\cite{CastroAlvaredo2019}, the R\'enyi entropy can be expressed through a twist-field one-point function:
\begin{equation}
\label{eq: n-PF}
S_n(t)=2\frac{\log\langle\mathcal{T}_n(0,t)\rangle_{\Psi,n}}{1-n}.
\end{equation}
This relation simplifies the derivation.

The quench action method provides a representation of the branch-point twist operator's one-point function as~\cite{Caux2013}
\begin{equation}
    \langle\mathcal{T}_n(0,t)\rangle_{\Psi,n} = \frac{{}_n\langle\Psi|\mathcal{T}_n(0,t)|\rho\rangle_{n}}{2{}_n\langle\Psi|\rho\rangle_{n}} + \mathrm{h.c.}
\end{equation}
Expressing the initial state as a squeezed state~\eqref{eq: SqSt}, we find an efficient Lehmann representation of the EE. The matrix elements between single eigenstates are written in terms of form factors~\cite{Smirnov1992}. Their form for branch-point twist operators is contained in the End Matter.
Time-dependent operator expectation values in field theories can contain both infrared (IR) and ultraviolet (UV) divergences~\cite{Sotiriadis2014,SchurichtEssler2012}.
Finite-volume regularization controls IR divergences by keeping the system size $L$ finite. Finite-volume matrix elements and their normalization then acquire factors with analytic $1/L$ dependence~\cite{Pozsgay2008}.
Momentum quantization alone does not impose a UV cutoff; in the present semi-local setting, the finite-volume scheme also regularizes the relevant UV contributions~\cite{SchurichtEssler2012}.

The semi-locality of the twist field is expressed by its braiding relation with the fundamental field $\mathcal{O}_j$, which creates or annihilates an excitation in replica $j$~\cite{Cardy2008}:
\begin{equation}
\label{eq: BP-BPTF}
\mathcal{T}_n(x)\mathcal{O}_j(y)=
\begin{cases}
\mathcal{O}_{j+1}(y)\mathcal{T}_n(x),& y>x,\\
\mathcal{O}_{j}(y)\mathcal{T}_n(x),& y<x,
\end{cases}
\end{equation}
where $j+1$ is understood modulo $n$ (see Fig.~\ref{fig: EE}b).
In finite volume, boundary conditions distinguish sectors associated with broken global symmetries. For semi-local operators, this distinction forces cancellations among matrix elements within the same symmetry sector.
In the proposed regularization, these cancellations remove the UV-divergent contributions from same-sector matrix elements~\cite{CalabreseEsslerFagotti2011,DiSalvo2025}.
For branch-point twist fields $\mathcal{T}_n$, the relevant broken symmetry is the replica symmetry, identified with $SU(n)$ for fermions~\cite{Cardy2008}. Bethe ansatz equations can distinguish its symmetry sectors. In particular, discrete permutations exchange excitations between replica sheets, and the braiding relation~\eqref{eq: BP-BPTF} implements a fundamental cyclic permutation of the fields $\mathcal{O}_j$.

The regularization scheme chosen allows for picking the residues of the poles in a controlled fashion. After a quantum quench, the most relevant ones are produced by annihilation poles. They encode resonant processes between the initial and final states of the theory. Their contributions are proportional to powers of time $t$, which can be exactly resummed~\cite{CalabreseEsslerFagotti2011}.
For this reason, the time evolution after a quantum quench of a semi-local operator's one-point function takes the general form after resumming the form factors~\cite{CalabreseEsslerFagotti2011,DiSalvo2025}
\begin{equation}
\label{eq: PFtime}
\mathcal{Z}_n(t)=f_n(t)e^{-\Gamma_n t}.
\end{equation}
Thus $R_n=\Gamma_n/(n-1)$, while $\delta S_n(t)=\log f_n(t)/(1-n)$ describes the remaining contributions.
For twist fields, this decomposition connects the relaxation exponent of a semi-local observable to entanglement production~\cite{DiSalvo2025}.
The central challenge is to determine $\Gamma_n$, typically expressed as a power series in the pair amplitudes $K_{ab}$.

\textit{Comparison with known results.}
The linear growth rate~\eqref{eq: EERes} agrees with the quasiparticle picture, which has been tested numerically in many lattice and continuum models~\cite{AlbaCalabrese2017,DeChiara2006,Fagotti2008,Lauchli2008,Blass2012,Cotler2016} and established analytically in free and conformal theories~\cite{CalabreseCardy2005}.
The R\'enyi growth rate~\eqref{eq: RERes} likewise agrees with results obtained using thermodynamic arguments and spacetime duality~\cite{AlbaCalabreseRenyi17,Bertini2022}.
These rates are encoded in the exponent of Eq.~\eqref{eq: PFtime}, which can be obtained using a determinant representation~\cite{Granet2020,PhDthesis}. Related representations have been used in the Ising field theory~\cite{Mussardo2010} and the impenetrable Bose gas~\cite{Slavnov1990,Gohmann2026}, both of which admit fermionic descriptions. Cauchy determinant representations of semi-local operator expectation values are connected to the hidden Grassmannian structure of integrable models~\cite{JimboMiwaSmirnov}. Practical implementations remain limited; one example concerns thermal expectation values of exponential operators in the sinh-Gordon model~\cite{NegroSmirnov}. Our calculation provides another application.

The framework also resolves contributions beyond the linear growth described by the quasiparticle picture~\cite{AlbaCalabrese2017,CastroAlvaredo2019}.
In Eq.~\eqref{eq: Result}, the corrections $\delta S_n$ arise from interference between processes that create or annihilate entangled particle pairs.
These corrections can be organized by the number of particles involved in each interference process. They can matter at early times and persist in interacting theories, with power-law decay at late times.

We illustrate the result in the Ising field theory, which describes free Majorana fermions, and in the sine-Gordon model, an interacting integrable theory with non-diagonal scattering~\cite{Mussardo2010}.
For the Ising theory, the linear growth rate, R\'enyi entropies, and decay of oscillations agree with lattice results~\cite{Fagotti2008} and a continuum linked-cluster expansion~\cite{CastroAlvaredo2019}.
For the sine-Gordon model, Eq.~\eqref{eq: EERes} agrees with predictions for the linear growth of entanglement in the XXZ chain~\cite{AlbaCalabrese2017}, providing a check of the framework.

Our calculation does not produce the instantaneous EE shift reported for the free Ising theory in Ref.~\cite{CastroAlvaredo2019}. In our regularization, this contribution comes from diagonal branch-point twist-field matrix elements that cancel because of the replica-sector structure. The infinite-volume UV regularization used in Ref.~\cite{CastroAlvaredo2019} treats these contributions differently~\cite{SchurichtEssler2012}. The shift may therefore depend on the regularization convention; a constant entropy offset does not affect the dynamics of the system.

\textit{Conclusions and outlook.}
We have studied the exact time evolution of half-line EE after a global quantum quench using form factors.
This method connects the dynamics of a macroscopic quantity, EE, to microscopic relaxation processes without assuming a thermodynamic relation between EE and other observables.

We identify two main processes contributing to the out-of-equilibrium dynamics of EE.
Annihilation pole processes yield linear growth.
They are generated by resonant processes, spreading the entanglement ballistically.
This is particularly evident when comparing our theory to the quasiparticle picture, a construction that assumes particle pairs to be moving freely in the system~\cite{AlbaCalabrese2017}.
The processes that induce interference between particle-number sectors produce oscillatory corrections.
They drive equilibration as well, revealing the role of creation and annihilation of particle pairs in the dynamics of the system.
The associated power-law decay in time signals the erasure of initial-state memory at the local level, in stark contrast to the linear growth of the semi-local contribution acting at macroscopic scales~\cite{DiSalvo2025}.

A central assumption is the squeezed form of the initial state~\eqref{eq: SqSt}. Agreement with quasiparticle and thermodynamic results supports this choice within the quenches considered here. Such states have short-range entanglement, a feature they share with ground states~\cite{Schollwoeck2011}.
Other excited states can have longer-range entanglement and substantially different EE dynamics~\cite{Chalas25}. Cross-cap states, which carry nontrivial topological structure, provide one possible extension because their form resembles that of squeezed states.

Quenches between different phases may involve bound states in the initial state. In such cases, the exponent governing semi-local operator relaxation has been found to scale as $t\sqrt{t}$ rather than linearly in $t$~\cite{Horvath-18}. Applying our method there could test the quasiparticle picture beyond the present setting.
A finite-interval extension would require the time-dependent twist-field two-point function and control of the crossover to saturation. The quench action method and spacetime duality~\cite{Bertini2022} may help develop this extension.

Symmetry-resolved entropies separate EE into contributions from different symmetry sectors of the Hilbert space~\cite{Goldstein2018}.
A related quantity, entanglement asymmetry, measures subsystem symmetry breaking and has been used to characterize the quantum Mpemba effect~\cite{Ares2023,Rylands2024}.
Quasiparticle descriptions have also been proposed for symmetry-resolved entanglement dynamics~\cite{Parez2021}.
Our framework could be extended to calculate symmetry-resolved EE and related replicated R\'enyi quantities~\cite{Rottoli2025}.
Charged twist fields offer a route to symmetry-resolved EE dynamics~\cite{Rottoli2025}, provided their form-factor analytic structure can be established. Their different symmetry may change the relevant pole structure, which must be understood before extending the present results.

\textit{Acknowledgments.}
We thank Filiberto Ares, Bruno Bertini, Pasquale Calabrese, Viktor Eisler, and Igor Gornyi for useful discussions.
J.D.N. acknowledges support from the European Research Council (ERC)
Starting Grant No.~101042293 (HEPIQ) and the Agence Nationale de la
Recherche (ANR) under grant ANR-22-CPJ1-0021-01.
This work is part of the D-ITP consortium, a program of the Dutch Research Council (NWO) that is funded by the Dutch Ministry of Education, Culture and Science (OCW).

\bibliography{references}

\onecolumngrid

\section*{End Matter}

\textit{Branch-point twist field form factors.}
Form factors of local and semi-local operators $\mathcal{O}$ in an integrable field theory are defined as~\cite{Smirnov1992,Mussardo2010}
\begin{equation}
    \label{eq: FFDef}
		F^\mathcal{O}_N(\theta_1,\dots,\theta_N)_{a_1,\dots,a_N} 
		= \langle 0 |\mathcal{O}|\theta_1,\dots,\theta_N\rangle_{a_1,\dots,a_N},
\end{equation}
and the full matrix elements can be recovered by the means of the so-called Smirnov formula~\cite{Smirnov1992}.

For branch-point twist operators, it is possible to decompose the form factors in the following universal form~\cite{Cardy2008,Mussardo2010}
\begin{equation}
    \label{eq: TOFF} F_{N,\mu_1\dots\mu_N}^n(\theta_1,\dots,\theta_N) = \tau_n H^n_N(x_1,\dots,x_N)\prod_{i<j}^N\frac{F^n_{min,\mu_i\mu_j}(\theta_i-\theta_j)}{x_i+x_j},
\end{equation}
by the means of the following notation.
The replica index $\mu$ indicates the Riemann sheet the excitation is placed on; the new variable $x$ is related to the rapidity of the particle and the replica index by the definition $x=e^{\theta+2\ii\pi(\mu-1)/n}$; the prefactor $\tau_n$ is the vacuum expectation value of the twist field in the replicated theory; $H_N^n$ is a symmetric polynomial of order $N$; $F_{min}^n$ is the minimal form factor, which encodes the properties of the scattering theory, i.e., the dependence from the S-matrix~\cite{Cardy2008}.
We omitted the dependence from the different particle species without any loss of generality.
The specific form of $H$ and $F_{min}$ can be uniquely fixed in the so-called form factor bootstrap program~\cite{Mussardo2010}.

\textit{Derivation of the linear growth.}
Ref.~\cite{Granet2020} introduced an exact computation of the relaxation exponent for magnetization in the transverse-field Ising chain after a global quench.
Ref.~\cite{PhDthesis} extended the construction to field theories and more general semi-local operators, including branch-point twist fields~\cite{Cardy2008}.
The procedure expresses the twist-field expectation value in Eq.~\eqref{eq: n-PF} as a Cauchy determinant and uses the identity
\begin{equation}
    \det{C} = \exp{\mathrm{Tr}\log{C}}.
\end{equation}
The analytic properties of the semi-local operator matrix elements determine the Cauchy matrix $C$; here the operator is the branch-point twist field $\mathcal{T}$.
Writing $C=1+M$, we expand the trace logarithm in powers of $M$, corresponding to an expansion in the excitation density $\rho^{(p)}_a(\theta)$ relative to the available-state density $\rho_a^{(t)}(\theta)$:
\begin{equation}
    \log{(1+M)} = \sum_{k=1}^\infty\frac{(-1)^{k+1}}{k}M^k.
\end{equation}
At each order, the term linear in time comes from a double-pole residue in the trace. We resum these terms exactly. The remaining, non-linear-in-time terms contribute to $f_n(t)$ and are treated separately~\cite{DiSalvo2025}.

\begin{figure}
    \centering
    \includegraphics[width=0.5\linewidth]{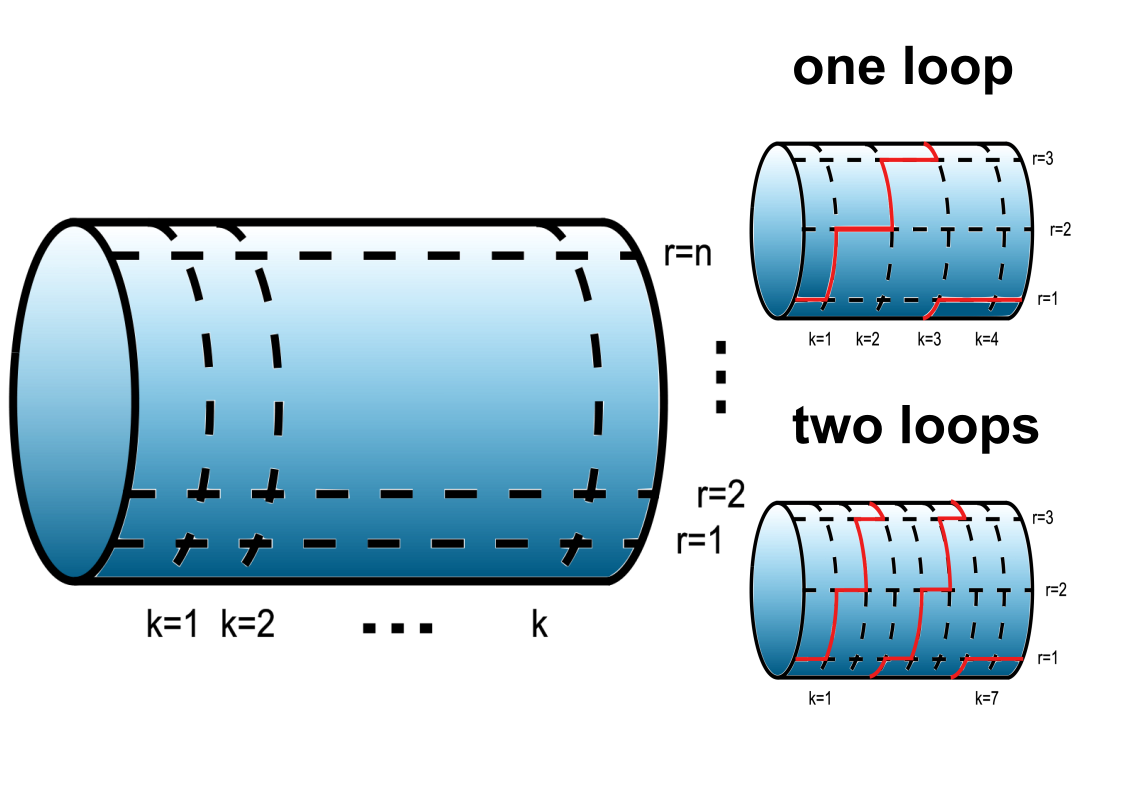}
    \caption{Combinatorial interpretation in terms of paths on a cylinder that start and end on a line labeled $r$ (equivalently, paths on a torus). At each crossing, a path can continue along line $r$ or move to line $r+1$. The cylindrical geometry makes $r$ periodic with period $n$. For $k<n$, only straight paths occur; for $k\ge n$, loops become possible. The right-hand examples show one-loop and two-loop configurations ($l=1$ and $l=2$) for $n=3$ replicas, at $k=4$ and $k=7$, respectively.}
    \label{fig:placeholder}
\end{figure}

The analytic structure of branch-point twist-field form factors is central to Eq.~\eqref{eq: EERes}.
These form factors have poles when the replica indices of an outgoing and an incoming particle either coincide or differ by one~\cite{Cardy2008}. The direction of the index shift distinguishes $\mathcal{T}$ from its Hermitian conjugate $\mathcal{T}^\dagger$.
In the trace, only the coincident-index channel contributes when the expansion order $k$ is smaller than the number of replicas $n$.
For $n\le k\le 2n-1$, an additional channel contributes when the replica index winds through all replica values; we call this configuration a loop.
At higher orders, the number $l$ of possible loops increases. This combinatorial structure organizes the sum as
\begin{equation}
    \frac{S_n(t)}{t} = \frac{1}{1-n}\sum_{a=1}^g\int\dd\theta ~\epsilon_a'(\theta)
    \left\{\sum_{k=1}^\infty\frac{n}{k}x_a^k(\theta)+\sum_{l=1}^{\infty}\frac{1}{l}\sum_{j=nl}^{\infty}\frac{j!}{(nl-j)!(nl)!}x_a^j(\theta)\right\}.
\end{equation}
Here $x_a(\theta)$ is the ratio of particle to available-state density defined in Eq.~\eqref{eq: xDef}.
Resumming the expression gives the $n$th R\'enyi entropy growth rate:
\begin{equation}
    \frac{S_n(t)}{t} = \sum_{a=1}^g\int\dd\theta~\epsilon_a'(\theta)\frac{\log\left[x_a^n + (1-x_a)^n\right]}{1-n},
\end{equation}
The replica limit $n\to1$ then yields Eq.~\eqref{eq: EERes}.

\textit{Derivation of the oscillating corrections.}
Oscillations in the replicated partition function~\eqref{eq: PFtime} appear in the prefactor $f_n(t)$. We expand it for small pair amplitude $K(\theta)$, corresponding to low stationary particle density $\rho_a^{(p)}$~\cite{DiSalvo2025}.
For a theory with one particle species of mass $m$, the oscillatory contribution to the $n$th R\'enyi entropy begins as
\begin{equation}
        \delta S_n(t)=
        \frac{1}{1-n}\log\left[1 + \int_{0}^{+\infty}\frac{\dd\theta}{2\pi}K(\theta)\hat{f}^n_2(-\theta,\theta)e^{2\ii mt\cosh\theta}+\dots\right],
\end{equation}
Here $\hat{f}^n_k$ is the $k$-particle branch-point twist-field form factor divided by its vacuum expectation value~\cite{Cardy2008}.
The ellipsis denotes higher-order terms, whose analytic continuation must be controlled before taking the $n\to1$ limit~\cite{CastroAlvaredo2019}.
Processes involving the fewest and lightest particles dominate the expansion. At the first nontrivial order, the EE correction is
\begin{equation}
    \int_{0}^{+\infty}\frac{\dd\theta}{2\pi}K(\theta) \frac{G(\theta)}{\cosh\theta+1}e^{2\ii mt\cosh\theta} \simeq \alpha_2\frac{\cos(2mt)}{(mt)^{3/2}},
\end{equation}
The right-hand side gives the late-time behavior for $t\gg1/m$. The dimensionless coefficient $\alpha_2$ depends on the small-rapidity behavior of $K(\theta)$ and $G(\theta)$, both of which vanish linearly there; their behavior is constrained by the scattering data~\cite{Mussardo2010,Smirnov1992,GhoshalZamolodchikov1993}.
The oscillation frequency $2m$ is the rest energy of a particle pair. Higher orders and multiple species follow the same organizing principle.

\textit{Replica number dependence of mode fillings.}
The mode fillings $x_{a,n}(\theta)$ follow from generalized thermodynamic Bethe ansatz equations~\cite{AlbaCalabreseRenyi17}.
They are related to the pseudoenergies $\varepsilon_{a,n}$ by
\begin{equation}
    x_{a,n}(\theta) = \frac{1}{1+e^{\varepsilon_{a,n}}}.
\end{equation}
Replica-dependent state normalization modifies these quantities. For a fermionic system, the pseudoenergies satisfy
\begin{equation}
    \varepsilon_{a,n}(\theta) = n\log{D_a(\theta)} + \mu_{a,n}(\theta) - \sum_{b=1}^g\left[\varphi_{ab}*\log\left(1+e^{-\varepsilon_{b,n}}\right)\right](\theta),
\end{equation}
Here $*$ denotes integral convolution, and the scattering matrix determines the kernel $\varphi_{ab}(\theta)$~\cite{Mussardo2010}.
The driving term $\log D_a(\theta)$ encodes the quench through the extensive part of the overlap between the initial and representative states~\cite{Caux2013}.
The additional ``chemical potential" $\mu_{a,n}(\theta)$ accounts for the normalization shift.

To obtain mode fillings with replica-independent normalization, we determine $\mu_{a,n}$ self-consistently from
\begin{equation}
    0= \int_0^\infty\dd\theta~\epsilon'_a(\theta)\log{\left[1+e^{-\varepsilon_{a,n}(\theta)}\right]},
\end{equation}
which imposes the stated normalization condition on the stationary state.

\textit{Connection to results in Ref.~\cite{Bertini2022}.}
To compare our R\'enyi growth rate with Ref.~\cite{Bertini2022}, we factor $(1-x_n)^n$ out of the logarithm:
\begin{equation}
    R_n = 2\int_0^\infty\frac{\dd\theta}{2\pi}\,
\epsilon'(\theta)\frac{\log[x_{n}^n+(1-x_{n})^n]}{1-n} = \frac{2}{1-n}\int_0^\infty\frac{\dd\theta}{2\pi}\,
\epsilon'(\theta)\log\left[1+\left(\frac{x_{n}}{1-x_n}\right)^n\right] + \frac{2n}{1-n}\int_0^\infty\frac{\dd\theta}{2\pi}\,
\epsilon'(\theta)\log(1-x_{n}).
\end{equation}
For clarity, we suppress the species label in this comparison.

We first show how the first term reproduces Ref.~\cite{Bertini2022}. Define the unnormalized $n$-replica filling fraction $\vartheta_n$ by
\begin{equation}
    (1-\vartheta_n)^{-1} = 1+\left(\frac{x_{n}}{1-x_n}\right)^n.
\end{equation}
We then write
\begin{equation}
    \vartheta_n = \frac{1}{1+\eta_n},
\end{equation}
and adopt the relation used in Ref.~\cite{Bertini2022}:
\begin{equation}
    \eta_n(\theta) = \frac{[\eta(\theta)]^n}{\chi_n(\theta)},
\end{equation}
where the unnormalized single-replica filling fraction is
\begin{equation}
    \vartheta \equiv \vartheta_1 = \frac{1}{1+\eta}.
\end{equation}
Comparing the thermodynamic Bethe ansatz equations for $\vartheta_n$ and $\vartheta$ then gives the mapping equation for $\chi_n$ from Ref.~\cite{Bertini2022}:
\begin{equation}
    \log\chi_n(\theta) = \int_{-\infty}^{+\infty}\frac{\dd\xi}{2\pi}\varphi(\xi-\theta)\log\left\{[1-\vartheta(\xi)]^n+\frac{\vartheta(\xi)}{\chi_n(\xi)}\right\},
\end{equation}
These equations differ from ours because they do not include the normalization term $\mu_n(\theta)$.
With these substitutions, the first contribution to the growth rate becomes
\begin{equation}
    2\int_0^\infty\frac{\dd\theta}{2\pi}\,
\epsilon'(\theta)\frac{\log\left[1-\vartheta_n\right]}{1-n} = \frac{2}{1-n}\int_0^\infty\frac{\dd\theta}{2\pi}\,
\epsilon'(\theta)\log\left[(1-\vartheta)^n+\frac{\vartheta^n}{\chi_n}\right],
\end{equation}
in agreement with Ref.~\cite{Bertini2022}.

The second term is identified with the saddle-point value of the quench action~\cite{AlbaCalabreseRenyi17}, which is set to zero for normalized replicated stationary states $|\rho\rangle_n$.
Under this normalization, the second term vanishes and the full growth rate agrees with Ref.~\cite{Bertini2022}.

\end{document}